\documentclass[journal]{IEEEtran}
\usepackage{config}
\usepackage{tikz}
\usepackage{float}

\usepackage{algorithm}

\usepackage{amssymb}
\newsavebox{\titlebox}

\usepackage{algpseudocode}

\definecolor{unipiblue}{RGB}{4, 71, 123}

\newcommand{\coreroute}{\textsf{\small CoReRoute}\xspace}

\begin{document}

\title{Continuous Routing Repair\\ in Software-Defined Networks}


\author{
\IEEEauthorblockN{Leonardo Signore,  Jacopo Massa, Giulia Punzi, Stefano Forti\\}
\IEEEauthorblockA{
    \textit{Department of Computer Science},
    \textit{University of Pisa},
    Italy
  }
\thanks{\textsuperscript{*}Corresponding author: Stefano Forti (stefano.forti@unipi.it)}
}


\markboth{
}{Signore \MakeLowercase{\textit{et al.}}: Continuous Routing Repair in Software-Defined Networks}

\maketitle

\begin{abstract}
Managing routing configurations in dynamic Software-Defined Networks requires prompt adaptation to infrastructure changes while maintaining Quality of Service (QoS) and limiting network reconfiguration. In this article, we introduce \emph{Continuous Routing Repair}, a declarative methodology that leverages continuous reasoning to preserve valid routes and incrementally repair only those violating bandwidth or latency requirements. We formalise routing repair as an optimisation problem that maximises the number of repaired flows, minimises routing changes, and minimises end-to-end delay. We implement our approach in \coreroute, an open-source prototype featuring a cut-off exhaustive and a heuristic repair strategies. Experiments show that the heuristic matches the cut-off exhaustive strategy in 95\% of repairs. Across our experiments, continuous repair achieves a mean speedup of 14.1$\bf\times$ over from-scratch rerouting, reaching up to 54.4$\bf\times$. On average, it reduces the percentage of changed flows by 63.2\% and the symmetric-difference distance by 71.1\%, at the cost of only 0.8\% higher end-to-end delay.
\end{abstract}


\IEEEpeerreviewmaketitle

\section{Introduction}
\label{sec:introduction}

\IEEEPARstart{M}{odern} distributed applications increasingly rely on network communication whose performance directly affects the Quality of Service (QoS) experienced by end users. This is very relevant in Cloud-Edge computing, where application services can be deployed across geographically distributed resources and may feature latency-sensitive or bandwidth-intensive communication, thus requiring guarantees such as a maximum end-to-end delay or a minimum throughput.

Software-Defined Networking (SDN) provides a suitable paradigm to manage such requirements. By separating the \emph{control plane} from the \emph{data plane}, SDN moves network control  to a logically centralised controller that maintains a network-wide view of the infrastructure and can program the forwarding behaviour of SDN switches~\cite{kreutz2015sdn}. P4~\cite{bosshart2014p4}, for instance, enables programmable packet-processing pipelines, including match-action tables that can be populated and updated by the controller through the P4Runtime application programming interface (API)\footnote{\url{https://p4lang.github.io/p4runtime/spec/main/P4Runtime-Spec.html}} to implement a specific forwarding behaviour. Hence, an SDN controller can determine suitable paths for individual traffic flows and enforce them by installing the required match-action entries in the switches along those paths.

Such programmability makes SDN particularly suitable for QoS-aware routing, as a controller can determine routes that satisfy requirements on end-to-end delay and available bandwidth~\cite{karakus2017qos,guck2018qos}. For instance, a flow can be routed only through paths whose cumulative delay remains below a given threshold and whose residual capacity is sufficient to accommodate its bandwidth requirements.

However, determining a valid routing configuration once does not guarantee that such requirements will remain satisfied throughout the lifetime of the application. Links or switches may fail, available bandwidth may decrease, and link latencies may increase due to congestion or other variations. As a consequence, a route that initially satisfies the QoS requirements of a flow may later become invalid, although other already established routes remain valid.
When this happens, fully recomputing the routing configuration from scratch unnecessarily involves flows whose routes are still valid, potentially increasing decision-making time and introducing unnecessary changes to the forwarding configuration. A more conservative strategy consists in identifying the flows that have become invalid and \emph{repairing} only their routes, while preserving valid ones. This reduces the size of the routing problem to be solved and, by selecting new routes that differ as little as possible from the previous ones, limits the forwarding state affected by network reconfiguration.

This idea closely relates to \emph{continuous reasoning}. Originally employed to incrementally analyse evolving software codebases~\cite{calcagno2015moving}, continuous reasoning has more recently been applied to the runtime management of multi-service applications over Cloud-Edge infrastructures~\cite{Forti26SepLogic,forti2022declarative,herrera2024multilayered}. Rather than recomputing an application placement from scratch after a change in the infrastructure state or application requirements, continuous reasoning identifies the services that need repair and limits decision-making to those services, while preserving the unaffected ones. This can reduce decision-making time and avoid unnecessary service migrations.

This article investigates the problem of continuously repairing routing configurations in SDN settings~\cite{DBLP:journals/fgcs/MassaFPDBCE26,DBLP:journals/tplp/FortiPB22}, applying the continuous reasoning principle to QoS-aware routing. Our ultimate goal can be stated as follows:
\begin{quote}\em
	Given a previously valid routing for a set of traffic flows and a variation in the network infrastructure, we aim at restoring a QoS-compliant routing configuration by preserving valid routes and repairing only invalid ones, while minimising changes with respect to the previous routing configuration.
\end{quote}

\smallskip\noindent
Overall, this article makes the following contributions:
\begin{itemize}
\item a \textit{declarative formalisation} of the continuous routing repair problem, with an exhaustive strategy and a heuristic one that trades optimality for speed,
\item \coreroute, an open-source \textit{prototype}\footnote{All code is publicly available at: \url{https://github.com/di-unipi-socc/coreroute}} implementing both strategies, and
\item an \textit{accuracy assessment} of the proposed heuristic strategy against the exhaustive strategy on networks up to 40 nodes,
\item a \textit{scalability assessment} of continuous reasoning against from-scratch rerouting on networks up to 1000 nodes.
\end{itemize}

\noindent
The rest of this article is organised as follows.
\Cref{sec:motivating-scenario} introduces a motivating scenario, while~\cref{sec:Continuous routing repair} formalises the continuous routing repair problem and presents the proposed approach.~\cref{experimental-results} reports the experimental evaluation. Last,~\cref{related-work} discusses related work and~\cref{conclusions} concludes.
\color{black}

\section{Motivating scenario}
\label{sec:motivating-scenario}

\noindent Consider a small-scale network infrastructure connecting two hosts, H1 and H2, through eight SDN switches (i.e., routers), R1, R2, \ldots, R8, as shown in~\cref{fig:motivating-scenario-topology}. Each link is associated with its bandwidth capacity, expressed in
Megabits per second (Mbps), and its physical length, expressed in kilometres (km). For instance, the link interconnecting R1 and R2 features a bandwidth of 12 Mbps and a length of 300 km.

In this scenario, application services s1 and s2 are deployed on top of hosts H1 and H2, respectively, and communicate through two traffic flows, viz. Flow A and Flow B, that need to be routed through a network path connecting H1 to H2. Both flows require a path providing at least 6 Mbps of available bandwidth and an end-to-end delay of at most 12 ms.

The end-to-end delay along a path is computed by summing the processing, transmission, propagation, and queueing delays incurred at each traversed hop~\cite{kurose2017computer}. Processing delay is typically negligible ($\sim\mu\text{s}$), while queueing delay depends on the current traffic load and queue occupancy. For a packet of size $L$ transmitted over a link with transmission rate $R$, the transmission delay is

{\footnotesize
\begin{equation}\label{eq:transm}
	d_{\mathrm{transm}} = \frac{L}{R},
\end{equation}
}

whereas, for a link of length $M$ and propagation speed $V$, the propagation delay is

{\footnotesize
\begin{equation}\label{eq:prop}
	d_{\mathrm{prop}} = \frac{M}{V}.
\end{equation}
}

We assume typical propagation speeds are approximately $2 \times 10^8$ m/s in optical fibres and a standard packet size of $L = 0.012$ Mbit.
For instance, assuming fibre links under low traffic conditions, and thus negligible queueing delay, packets traversing the R1--R2 link in~\cref{fig:motivating-scenario-topology}, with transmission rate 12 Mbps and length 300 km, incur a hop delay of

{\footnotesize
\[
	\frac{0.012~\text{Mbit}}{12~\text{Mbps}}
	+
	\frac{300~\text{km}}{200{,}000~\text{km/s}}
	=
	1~\text{ms}+1.5~\text{ms}
	=
	2.5~\text{ms}.
\]
}

Summing the hop delays along the two paths yields end-to-end delays of 8.54 ms for Flow A and 8.94 ms for Flow B, both within their 12 ms delay budget.

The throughput available to a flow along a path is limited by its bottleneck link~\cite{kurose2017computer}. Flow A's path is bottlenecked by R2--R3 and Flow B's by R6--R4, both at 8 Mbps; hence, both satisfy their 6 Mbps bandwidth requirement. Importantly, routing a flow over a link consumes part of its available bandwidth, reducing the residual bandwidth available to other flows and, consequently, their potentially valid routing options. For instance, after routing Flow B, the R1--R5 link has $10-6=4~\text{Mbps}$ of residual bandwidth, which is insufficient to accommodate Flow A.

\begin{figure*}[!t]
	\centering

	\definecolor{flowAcolor}{RGB}{0,114,178}   
	\definecolor{flowBcolor}{RGB}{230,159,0}   

	\definecolor{perturbcolor}{RGB}{0,0,0}
	\definecolor{candAcolor}{RGB}{0,114,178}   
	\definecolor{candBcolor}{RGB}{230,159,0}   
	\definecolor{candCcolor}{RGB}{0,158,115}   
	\definecolor{candDcolor}{RGB}{213,94,0}    

	\begin{subfigure}[t]{0.48\textwidth}
		\centering

		\adjustbox{max width=\linewidth, max height=0.42\textheight}{%
			\begin{tikzpicture}[
					router/.style={circle, draw, minimum size=0.8cm, font=\bf\normalsize},
					host/.style={rectangle, draw, minimum size=0.7cm, font=\bf\normalsize},
					linklabel/.style={font=\normalsize, align=center},
					flowA/.style={draw=flowAcolor, line width=2.4pt, dashed},
					flowB/.style={draw=flowBcolor, line width=2.4pt},
					plainlink/.style={line width=1pt}
				]

				\node[host] (H1) at (0, 0) {H1};
				\node[host] (H2) at (14, 0) {H2};

				\node[router] (R1) at (2, 0)  {R1};
				\node[router] (R2) at (5, 0)  {R2};
				\node[router] (R3) at (9, 0)  {R3};
				\node[router] (R4) at (12, 0) {R4};

				\node[router] (R5) at (2, -3.5)  {R5};
				\node[router] (R6) at (12, -3.5) {R6};

				\node[router] (R7) at (7, 1.6)  {R7};
				\node[router] (R8) at (7, -1.6) {R8};

				\draw[flowA, transform canvas={yshift=2pt}]
				(H1) -- (R1)
				node[linklabel, midway, black, above=3pt] {100 Mbps\\0km};

				\draw[flowB, transform canvas={yshift=-2pt}]
				(H1) -- (R1);

				\draw[flowA, transform canvas={yshift=2pt}]
				(R4) -- (H2)
				node[linklabel, midway, black, above=3pt] {100 Mbps\\0km};

				\draw[flowB, transform canvas={yshift=-2pt}]
				(R4) -- (H2);

				\draw[flowA]
				(R1) -- (R2)
				node[linklabel, midway, black, above=3pt] {12 Mbps\\300km};

				\draw[flowA]
				(R2) -- (R3)
				node[linklabel, midway, black, above=3pt] {8 Mbps\\500km};

				\draw[flowA]
				(R3) -- (R4)
				node[linklabel, midway, black, above=3pt] {15 Mbps\\200km};

				\draw[flowB]
				(R1) -- (R5)
				node[linklabel, left=0pt, midway, black] {10 Mbps\\400km};

				\draw[flowB]
				(R5) -- (R6)
				node[linklabel, below=2pt, midway, black] {12 Mbps\\100km};

				\draw[flowB]
				(R6) -- (R4)
				node[linklabel, right=0pt, midway, black] {8 Mbps\\500km};

				\draw[plainlink]
				(R2) to[bend left=30]
				node[linklabel, midway, above left=-5pt] {7 Mbps\\120km}
				(R7);

				\draw[plainlink]
				(R7) to[bend left=30]
				node[linklabel, midway, above right=-5pt] {9 Mbps\\140km}
				(R3);

				\draw[plainlink]
				(R2) to[bend right=30]
				node[linklabel, midway, below left=-4pt] {15 Mbps\\650km}
				(R8);

				\draw[plainlink]
				(R8) to[bend right=30]
				node[linklabel, midway, below right=-4pt] {14 Mbps\\700km}
				(R3);

				\draw[plainlink, bend left=55]
				(R1) to
				node[linklabel, above=6pt] {9 Mbps\\700km}
				(R4);

			\end{tikzpicture}%
		}

		\caption{Initial routing for Flow A (blue dashed) and B (orange solid).}
		\label{fig:motivating-scenario-topology}
	\end{subfigure}
	\hfill
	\begin{subfigure}[t]{0.49\textwidth}
		\centering

		\adjustbox{max width=\linewidth, max height=0.42\textheight}{%
			\begin{tikzpicture}[
					router/.style={circle, draw, minimum size=0.8cm, font=\bf\normalsize},
					host/.style={rectangle, draw, minimum size=0.7cm, font=\bf\normalsize},
					linklabel/.style={font=\normalsize, align=center},
					perturbed/.style={draw=perturbcolor, line width=2.8pt, dashed},
					selected/.style={draw=candAcolor, line width=2.4pt},
					rejectedB/.style={draw=candBcolor, line width=2.2pt},
					rejectedC/.style={draw=candCcolor, line width=2.2pt},
					rejectedD/.style={draw=candDcolor, line width=2.2pt}
				]

				\node[host] (H1) at (0, 0) {H1};
				\node[host] (H2) at (14, 0) {H2};

				\node[router] (R1) at (2, 0)  {R1};
				\node[router] (R2) at (5, 0)  {R2};
				\node[router] (R3) at (9, 0)  {R3};
				\node[router] (R4) at (12, 0) {R4};

				\node[router] (R5) at (2, -3.5)  {R5};
				\node[router] (R6) at (12, -3.5) {R6};

				\node[router] (R7) at (7, 1.6)  {R7};
				\node[router] (R8) at (7, -1.6) {R8};

				\draw[selected, transform canvas={yshift=2pt}]
				(H1) -- (R1)
				node[linklabel, midway, black, above=3pt] {100 Mbps\\0km};

				\draw[rejectedB, transform canvas={yshift=-2pt}]
				(H1) -- (R1);

				\draw[rejectedC, transform canvas={yshift=6pt}]
				(H1) -- (R1);

				\draw[rejectedD, transform canvas={yshift=-6pt}]
				(H1) -- (R1);

				\draw[selected, transform canvas={yshift=2pt}]
				(R4) -- (H2)
				node[linklabel, midway, black, above=3pt] {100 Mbps\\0km};

				\draw[rejectedB, transform canvas={yshift=-2pt}]
				(R4) -- (H2);

				\draw[rejectedC, transform canvas={yshift=6pt}]
				(R4) -- (H2);

				\draw[rejectedD, transform canvas={yshift=-6pt}]
				(R4) -- (H2);

				\draw[perturbed]
				(R2) -- (R3)
				node[linklabel, midway, above=3pt] {\textbf{2 Mbps}\\500km};

				\draw[selected, transform canvas={yshift=1.5pt}]
				(R1) -- (R2)
				node[linklabel, midway, black, above=3pt] {12 Mbps\\300km};

				\draw[rejectedB, transform canvas={yshift=-1.5pt}]
				(R1) -- (R2);

				\draw[selected, transform canvas={yshift=1.5pt}]
				(R3) -- (R4)
				node[linklabel, midway, black, above=3pt] {15 Mbps\\200km};

				\draw[rejectedB, transform canvas={yshift=-1.5pt}]
				(R3) -- (R4);

				\draw[selected]
				(R2) to[bend left=30]
				node[linklabel, midway, above left=-5pt] {7 Mbps\\120km}
				(R7);

				\draw[selected]
				(R7) to[bend left=30]
				node[linklabel, midway, above right=-5pt] {9 Mbps\\140km}
				(R3);

				\draw[rejectedB]
				(R2) to[bend right=30]
				node[linklabel, midway, below left=-4pt] {15 Mbps\\650km}
				(R8);

				\draw[rejectedB]
				(R8) to[bend right=30]
				node[linklabel, midway, below right=-4pt] {14 Mbps\\700km}
				(R3);

				\draw[rejectedC, bend left=55]
				(R1) to
				node[linklabel, above=6pt] {9 Mbps\\700km}
				(R4);

				\draw[rejectedD]
				(R1) -- (R5)
				node[linklabel, left=0pt, midway, black] {10 Mbps\\400km};

				\draw[rejectedD]
				(R5) -- (R6)
				node[linklabel, below=2pt, midway, black] {12 Mbps\\100km};

				\draw[rejectedD]
				(R6) -- (R4)
				node[linklabel, right=0pt, midway, black] {8 Mbps\\500km};

			\end{tikzpicture}%
		}

		\caption{Candidate reroutes for Flow A after degradation of R2--R3.}
		\label{fig:motivating-scenario-candidates}
	\end{subfigure}

	\caption{
		Motivating scenario.
	}
	\label{fig:motivating-scenario}

\end{figure*}

Consider a variation of the network, where the bandwidth of link R2--R3 decreases from 8 Mbps to 2 Mbps. This violates Flow A's 6 Mbps bandwidth requirement and increases its end-to-end delay from 8.54 ms to 13.04 ms, above the tolerated 12 ms. Hence, Flow A needs to be rerouted, while Flow B remains valid and can be preserved.
As shown in~\cref{fig:motivating-scenario-candidates}, four alternative paths can be considered for Flow A, i.e. H1--R1--R4--H2 (5.07 ms), H1--R1--R2--R7--R3--R4--H2 (8.89 ms), H1--R1--R2--R8--R3--R4--H2 (12.95 ms), and H1--R1--R5--R6--R4--H2 (8.94 ms).

A feasible routing repair must satisfy Flow A's QoS requirements while accounting for the bandwidth already allocated to Flow B. Among feasible repairs, paths introducing fewer changes with respect to the previous route are preferred, as this limits communication disruption by reducing the amount of forwarding state affected by network reconfiguration. When multiple repairs introduce the same number of changes, the path with the lowest end-to-end delay is preferred to improve the performance of service communication.

The depicted scenario raises the following question:

\begin{center}
	\fbox{\begin{minipage}{0.95\linewidth}\em\centering
			How can the SDN controller reroute Flow A while preserving Flow B's valid route, satisfying QoS requirements, and minimising routing changes and, secondarily, end-to-end delay?
		\end{minipage}}
\end{center}

\noindent
In the following, we formalise the continuous routing repair problem by using this scenario to illustrate our proposal, and showing how the \coreroute prototype solves it.
\section{Continuous routing repair}
\label{sec:Continuous routing repair}

\noindent
In this section, after first introducing the declarative model of the problem at hand (\Cref{sec:knowledgerepresentation}) and the declarative definition of valid and optimal routing repair (\Cref{sec:valid_and_optimal_repair}), we introduce both an exhaustive strategy and a heuristic approach to identify optimal repairs within a cut-off or heuristic repairs, respectively (\Cref{sec:repair-strategies}).

\vspace{-3mm}
\subsection{Knowledge representation}
\label{sec:knowledgerepresentation}
\noindent
Our approach requires representing infrastructure elements, flow requirements, candidate routing paths, and flow routing.

\pptext{Infrastructure} We model an SDN infrastructure as a set of nodes and links, defined as Prolog facts of the following type.

Nodes can either be SDN switches or hosts. A host is an end-device capable of running application services that need to communicate through the network and it is denoted via facts of the form:

\begin{code}
    host(HostId, Services).
\end{code}

\noindent where \cd{HostId} is a unique identifier for the host device and \cd{Services} is the list of identifiers of the services that the host is currently executing. A switch is instead denoted as

\begin{code}
    switch(SwitchId, AvgQueueingDelay).
\end{code}

\noindent
where \cd{SwitchId} is a unique identifier for the switch device and \cd{AvgQueueingDelay} denotes its average queueing delay in seconds. The link that connects two devices is denoted as

\begin{code}
    link(N1, N2, Bandwidth, Length).
\end{code}

\noindent where \cd{N1} and \cd{N2} are the identifiers of the two devices the link connects, \cd{Bandwidth} is the link's capacity in Mbps, and \cd{Length} is the link's physical length in kilometres (km).

For instance, nodes H1 and R1, and link R1--R2 of~\cref{fig:motivating-scenario-topology} are represented as
\begin{code}
    host(h1, [s1]).
    switch(r1, 0.0).
    link(r1, r2, 12, 300).
\end{code}

\pptext{Flows, paths, path candidates and routing}
Building on this representation, we now turn to the representation of the network traffic demands.

A flow is a demand for traffic between two services that must be routed through the network respecting bandwidth and delay requirements. It is denoted via a fact of the form:

\begin{code}
    flow(FlowId, SrcService, DstService, MaxDelay, Rate).
\end{code}

\noindent where \cd{FlowId} is a unique identifier for the flow, \cd{SrcService} and \cd{DstService} are the source and destination services it should connect, \cd{MaxDelay} is the tolerated delay in seconds and \cd{Rate} is its transmission rate, i.e. the number of packets sent per second. A path is a route connecting two hosts on the network. It is denoted as:
\begin{code}
    path(PathId, Src, Dst, Nodes).
\end{code}
\noindent where \cd{PathId} is a unique identifier for the path, \cd{Src} and \cd{Dst} are its source and destination \cd{host}, and \cd{Nodes} is the list of nodes the path traverses between them.

Routing is the assignment of a path to a flow, and the set of all routing facts forms the routing configuration of the network. It is denoted as:
\begin{code}
    routing(FlowId, PathId).
\end{code}

\noindent where \cd{FlowId} is a unique identifier for the flow that is being routed and \cd{PathId} is a unique identifier for the path currently assigned to it.

For instance, flow \cd{fA}, connecting services \cd{s1} and \cd{s2} and routed along path \cd{p1}, is represented as:

\begin{code}
    flow(fA, s1, s2, 0.012, 500).
    path(p1, h1, h2, [h1, r1, r2, r3, r4, h2]).
    routing(fA, p1).
\end{code}

Predicate \cd{candidatePaths/2} collects the alternative paths generated for a flow whenever its current routing needs to be repaired. It is denoted as:
\begin{code}
    candidatePaths(FlowId, Paths).
\end{code}
\noindent where \cd{FlowId} is a unique identifier for the flow and \cd{Paths} is the list of unique identifiers for the paths proposed for it.

For instance, after a network variation invalidates flow \cd{fA}'s routing, its candidate paths may be represented as:

\begin{code}
    path(p2, h1, h2, [h1, r1, r4, h2]).
    path(p3, h1, h2, [h1, r1, r2, r7, r3, r4, h2]).
    path(p4, h1, h2, [h1, r1, r2, r8, r3, r4, h2]).
    path(p5, h1, h2, [h1, r1, r5, r6, r4, h2]).
    candidatePaths(fA, [p2, p3, p4, p5]).
\end{code}

\subsection{Valid and optimal routing repair}
\label{sec:valid_and_optimal_repair}

\noindent
Based on the knowledge representation of \Cref{sec:knowledgerepresentation}, we define when a path is a valid routing for a flow, describe how to construct a repair from a routing configuration, and formalise an optimal repair according to three criteria.

\paragraph{Valid repair}
To determine valid paths for a given flow, we rely upon a declarative specification that can generate and test the mapping of a flow onto a candidate path.

Predicate \cd{hopDelay/4} (\Cref{fig:hopdelay}) is used to compute the network delays as per the formulae discussed in~\cref{sec:motivating-scenario}. It retrieves the average queueing delay of node \cd{N1}\footnote{Predicate \fncd{queuingDelay(N1, QTime1)} returns zero delay for hosts.} (line 2), the propagation speed \cd{V} (line 3), and the average packet size \cd{PcktSize} of the considered flow (line 4). Lines 5--6 implement~\cref{eq:transm,eq:prop}, respectively. Line 7 sums the three contributions to obtain the overall hop \cd{Delay}.

\begin{figure}[H]
	\centering
	\begin{codenum}[firstnumber=1,gobble=8]
        hopDelay(FlowId, N1, N2, Delay) :-
            queuingDelay(N1, QTime1),
            propagationSpeed(V),
            pcktSize(FlowId, PcktSize),
            Dtrasm is PcktSize / Bandwidth,
            Dprop is Length / V,
            Delay is QTime1 + Dtrasm + Dprop.
    \end{codenum}
	\caption{Predicate \cd{hopDelay/4}.}
	\label{fig:hopdelay}
\end{figure}

Predicate \cd{requiredBandwidth/2} (\Cref{fig:bw}) computes the bandwidth a flow needs. It first retrieves the flow's packet size (line 9) and its transmission rate (line 10), then multiplies the two to obtain the required bandwidth \cd{UsedBw} (line 11).

\begin{figure}[H]
	\centering
	\begin{codenum}[gobble=8]
        requiredBandwidth(FlowId, UsedBw) :-
            pcktSize(FlowId, PcktSize),
            flow(FlowId, _, _, _, RateInHz),
            UsedBw is RateInHz * PcktSize.
    \end{codenum}
	\caption{Predicate \cd{requiredBandwidth/2}.}
	\label{fig:bw}
\end{figure}
Predicate \cd{validPath/3} (\Cref{fig:validPath}) checks whether a path is a valid routing for a flow, given the routings already committed in the infrastructure, stored in \cd{OkRoutings}. It first retrieves the flow's source and destination services and its delay budget (line 13), then retrieves the candidate path (line 14) and checks that its node list starts and ends at the path's declared source and destination (line 15). Lines 16--17 check that the source and destination hosts offer the services the flow requires i.e. \cd{SrcService} and \cd{DstService}, respectively. Lines 18--19 check the path's bandwidth, first deriving the flow's required bandwidth and then checking it is available along every link of the path. Lines 20--21 check the path's delay analogously, first deriving the path's delay and then verifying it does not exceed the flow's \cd{MaxDelay}.
\begin{figure}[H]
	\centering
	\begin{codenum}[gobble=8]
        validPath(FlowId, PathId, OkRoutings) :-                 
            flow(FlowId, SrcService, DstService, MaxDelay, _),            
            path(PathId, SrcHost, DstHost, Nodes),                        
            Nodes = [SrcHost|_], last(Nodes, DstHost),                    
            host(SrcHost,SrcServices),member(SrcService,SrcServices),  
            host(DstHost,DstServices),member(DstService,DstServices),  
            requiredBandwidth(FlowId, UsedBw),                            
            pathBandwithOk(FlowId, Nodes, UsedBw, OkRoutings),             
            pathDelayOk(FlowId, PathId, OkRoutings, Delay),               
            MaxDelay >= Delay.                                              
    \end{codenum}
	\caption{Predicate \cd{validPath/3}.}
	\label{fig:validPath}
\end{figure}

For instance, checking whether path \cd{p1} is a valid routing for flow \cd{fA}, given no other previously committed routing, corresponds to the query
\begin{code}
    validPath(fA, p1, []).
\end{code}
which succeeds if \cd{p1} connects the services required by \cd{fA}, has enough available bandwidth along all its links, and its delay does not exceed \cd{fA}'s \cd{MaxDelay}. If other flows are already routed, their routings are passed instead of the empty list, e.g. \cd{validPath(fA, p1, [routing(fB,p5)])}, so that the bandwidth they already use is accounted for.

We now describe how our prototype \coreroute implements continuous reasoning in two main steps. After a network variation, the set of flows is partitioned into $F_{\mathrm{ok}}$, containing valid (i.e. OK) flows whose current paths still satisfy their QoS requirements, and $F_{\mathrm{ko}}$, containing rev{invalid (i.e. KO) flows that require repair. We denote by $\mathcal{R}_{\mathrm{ok}}$ the set of current routings associated with flows in $F_{\mathrm{ok}}$. The prototype proceeds as follows, aiming at preserving $\mathcal{R}_{\mathrm{ok}}$ unchanged and assigning a new path only to flows in  $F_{\mathrm{ko}}$:

\begin{enumerate}
	\item it partitions the flows into $F_{\mathrm{ok}}$ and $F_{\mathrm{ko}}$ by relying on \cd{validPath/3} (\Cref{fig:validPath}).
	\item it preserves $\mathcal{R}_{\mathrm{ok}}$ and repairs only the flows in $F_{\mathrm{ko}}$ by relying on \cd{repair/4} (\Cref{fig:repair}).
\end{enumerate}

\noindent
Step 1 is implemented by predicate \cd{partition/2} (\Cref{fig:partition}), which collects all flow routings and calls predicate \cd{partition/3} (line 23). The latter checks the \cd{validPath} predicate on each flow.  Those still valid are put into \cd{OkFlows}. The others go into \cd{KoFlows} (lines 25--27).

\begin{figure}[H]
	\centering
	\begin{codenum}[numbers=right,gobble=8,firstnumber=22]
        partition(OkFlows, KoFlows) :-
            all(Flows), partition(Flows, OkFlows, KoFlows).

        partition(Flows, OkFlows, KoFlows) :-
            findall(routing(FId, PId), 
            (routing(FId,PId), validPath(FId, PId, Flows)),
            OkFlows), subtract(Flows, OkFlows, KoFlows).
    \end{codenum}
	\caption{Predicates \cd{partition/2} and \cd{partition/3}.}
	\label{fig:partition}
\end{figure}

The predicate \cd{repair/4} (\Cref{fig:repair}) builds a new routing configuration by processing each flow in the list of KO flows in sequence. For each flow, the first clause retrieves its candidate paths (line 29) and tries them one by one (line 30), selecting through backtracking a path that satisfies \cd{validPath/3} (line 31) and recursively processing the remaining flows with that path added to \cd{Fixed} (line 32). If none of the candidate paths is valid, the second clause leaves the flow unrepaired and adds it to \cd{F} (lines 33--34). Finally, the base clause returns \cd{Fixed} as the final routing configuration.

\begin{figure}[H]
	\centering
	\begin{codenum}[numbers=right,gobble=8]
        repair([routing(FlowId,_)|Rest], Fixed, NewR, F) :-
            candidatePaths(FlowId, Candidates),
            member(PathId, Candidates),
            validPath(FlowId, PathId, Fixed),
            repair(Rest, [routing(FlowId, PathId)|Fixed], NewR, F).
        repair([Ko|Rest], Fixed, NewR, [Ko|F]) :-
            repair(Rest, Fixed, NewR, F).
        repair([], Fixed, Fixed, []).
    \end{codenum}
	\caption{Predicate \cd{repair/4}.}
	\label{fig:repair}
\end{figure}

Building on this foundation, we define how valid repairs are compared and what constitutes an optimal repair.

\paragraph{Optimal valid repair}

As described above, after a network variation we preserve the routing configuration $\mathcal{R}_{\mathrm{ok}}$ associated with flows in $F_{\mathrm{ok}}$ and attempt to repair only the flows in $F_{\mathrm{ko}}$. A valid repair may successfully assign a new path to all or only some of the latter flows. Those for which no feasible path can be found remain unrouted.

It is clear that not all valid repairs are equally desirable, e.g. in terms of changes in the network configuration that are needed and in terms of end-to-end QoS. Thus, besides repairing as many flows as possible, we aim at limiting the changes introduced with respect to the previous routing and, secondarily, the delay of the resulting paths.

To quantify routing disruption, let $P_{f}$ denote the previous path of a
flow and $P_{f}'$ its repaired path. We measure the changes between them
via their symmetric-difference distance:

{\footnotesize
	\begin{equation}
		d_{\triangle}(P_{f},P_{f}')
		=
		\left|L(P_{f})\triangle L(P_{f}')\right|
		\label{eq:symmetric-distance}
	\end{equation}
}

\noindent
where $L(P_f)$ denotes the set of links traversed by $P_f$. Thus, $d_{\triangle}(P_f,P'_f)$ counts the links removed from or added to the previous path by the repair. For an initially unrouted flow we let $L(P_f)=\emptyset$, whereas for a flow that cannot be repaired we let $L(P'_f)=\emptyset$. A lower distance is therefore a proxy for fewer changes to the forwarding state. Such distance has been used in the literature~\cite{hanaka2022computing,fluschnik2023multistage} to measure path difference in path similarity or diversity contexts.

We compare valid repairs according to three criteria, applied in the following order:
\begin{enumerate}
	\item \emph{repairability}: prefer the repair that successfully
	      reroutes the largest number of flows in $F_{\mathrm{ko}}$,
	\item \emph{routing disruption}: among repairs with the same repairability, prefer the one that minimises the cumulative symmetric-difference distance from all previous paths, and
	\item \emph{end-to-end delay}: among repairs with the same repairability and routing disruption, prefer the one with the lowest average end-to-end delay over the repaired flows.
\end{enumerate}

\noindent
Hence, an optimal repair first repairs as many flows as possible, then changes as little as possible with respect to the previous routing configuration and, finally, uses end-to-end delay to break any remaining ties.
Before presenting our repair strategies, we prove that the problem is NP-hard via a polynomial-time reduction from the undirected Maximum Edge-Disjoint Paths (MEDP) problem~\cite{fleszar2016newalgorithmsmaximumdisjoint}.

\begin{lemma}
	Maximising the number of repaired flows in routing repair is NP-hard, even disregarding delay constraints and routing disruption.
\end{lemma}

{\footnotesize
	\begin{proof}
		Given an undirected graph $G$ and $m$ node pairs $(s_1,t_1),\ldots,(s_m,t_m)$, MEDP asks for the maximum number of pairs that can be connected by pairwise edge-disjoint paths. MEDP is NP-complete when $m$ is part of the input~\cite{fleszar2016newalgorithmsmaximumdisjoint}.

		Given an MEDP instance $(G,\{(s_i,t_i)\}_{i=1}^{m})$, use $G$ as the SDN network. For each node pair $(s_i,t_i)$, attach distinct new hosts $a_i$ and $b_i$ to $s_i$ and $t_i$, respectively, and introduce a flow from $a_i$ to $b_i$ requiring exactly one unit of bandwidth. Give every link a capacity of one unit. Delay bounds are chosen to be non-binding and routing-disruption costs are disregarded.

		Let all $m$ flows be initially unrouted, so that all of them require repair.
		Each repaired route must traverse an $s_i$--$t_i$ path in $G$. Since demands and capacities are unitary, all $m$ flows can be repaired if and only if $G$ contains pairwise edge-disjoint paths connecting all terminal pairs. The construction has polynomial size and can be performed in poly-time.
	\end{proof}
}

\noindent
The problem is therefore NP-hard. To solve it, we first present an exhaustive strategy that is optimal within a set cut-off on the length of network paths. Since this strategy turns out to be too expensive from a computational point of view, we then present a heuristic strategy that makes the problem tractable by trading optimality for lower execution time.

\subsection{Repair strategies}
\label{sec:repair-strategies}
\noindent
This section presents an exhaustive strategy that returns an optimal repair according to the criteria defined in \Cref{sec:valid_and_optimal_repair} and a heuristic strategy that approximates the same criteria at a substantially lower execution time.

\paragraph{Cut-off exhaustive strategy}
Computing an optimal repair requires exploring all feasible combinations of candidate paths, including the possibility of leaving some flows unrepaired. We assume that candidate generation includes all simple paths connecting each flow's endpoints within the prescribed cut-off. Given these candidates, \cd{repair/4} explores, through Prolog's backtracking, every valid candidate path for each flow, as well as the alternative of leaving that flow unrepaired even when a valid path exists (second clause of \Cref{fig:repair}). 
\Cref{alg:exhaustive-routing} therefore collects all repairs reachable through \cd{repair/4}'s backtracking into \cd{Sols} with a single \cd{findall/3} call\footnote{Predicate \fncd{findall(Template, Goal, List)} is a Prolog \textit{built-in} that collects in \cd{List} all instances of \cd{Template} obtained by satisfying \cd{Goal} through backtracking. If \cd{Goal} has no solutions, \cd{List} is empty.} (line~1). Function \textsc{Best} (line~2) then selects from \cd{Sols} a repair that optimises the criteria of \Cref{sec:valid_and_optimal_repair}.
If several solutions tie on all three criteria, the first enumerated solution is retained. If the search completes, the resulting routing \cd{BestR} is optimal.

\begin{algorithm}[H]
	\caption{\textsc{ExhaustiveRepair}.}
	\label{alg:exhaustive-routing}
	\begin{algorithmic}[1]
		\Require List of KO flows \cd{Flows} with their previous paths,
		preserved OK routing \cd{OkR}
		\Require All candidate paths, precomputed and retrievable via \cd{candidatePaths/2}
		\Ensure Optimal routing \cd{BestR}
		\State $\cd{Sols} \gets \textsc{FindAll}(
			\cd{NewR}, \cd{repair(Flows, OkR, NewR, \_)})$
		\State $\cd{BestR} \gets \textsc{Best}(\cd{Sols})$
		\State \Return $\cd{BestR}$
	\end{algorithmic}
\end{algorithm}

For instance, when applied to the motivating scenario of \cref{fig:motivating-scenario}, the exhaustive strategy of \cref{alg:exhaustive-routing} selects H1--R1--R2--R7--R3--R4--H2 as the repair for Flow A.
The exhaustive strategy relies on 
depth-first search to compute all candidate paths between flows' endpoints. Exhaustive path enumeration can be prohibitively expensive in large graphs~\cite{punzi2023efficient}, as even counting the number of paths between two nodes is a \#P-complete problem~\cite{valiant1971complexity}. As the network size grows, such an algorithm does not terminate within reasonable time bounds. Thus, we implement (and will assess later on) a cut-off exhaustive strategy that only considers paths within a cut-off distance (viz. twice the network diameter by default).
Even with such an optimisation, the exhaustive repair quickly becomes too expensive over large problem instances, as it requires exploring a combinatorial search space.

\paragraph{Heuristic repair}

The above considerations motivate the need for the heuristic strategy presented next and listed in the pseudocode of \Cref{alg:heuristic-repair}. It processes KO flows in increasing order of required bandwidth (line 1). For each flow, it generates a list of candidate paths via the function \textsc{GenerateCandidates} (line 3) and hands them to \cd{repair/4} (\Cref{fig:repair}) (line 5) to obtain a solution consisting of \cd{NewR}, i.e. the list of new valid routings, and \cd{F'}, i.e. the list of flows for which no valid path was found.

\begin{algorithm}[H]
	\caption{\textsc{HeuristicRepair}.}
	\label{alg:heuristic-repair}
	\begin{algorithmic}[1]
		\Require Set of KO flows $F$, previous routing \cd{OldR}
		\Ensure Repaired routing \cd{NewR}, unrepaired flows \cd{F'}

		\State $F \gets \textsc{SortByIncreasingDemand}(F)$
		\ForAll{$\cd{f} \in F$}
		\State $\cd{candidatePaths}(\cd{f}) \gets \textsc{GenerateCandidates}(\cd{f})$
		\EndFor

		\State \cd{repair(F, OldR, NewR, F')}
		\State \Return $\cd{NewR}, \cd{F'}$
	\end{algorithmic}
\end{algorithm}

\noindent
Our heuristic strategy is designed around the three optimality criteria of \Cref{sec:valid_and_optimal_repair}, approximating them through a sequence of ordering and tie-breaking choices. Repairing flows in increasing order of bandwidth requirement improves the chances of successfully repairing subsequent flows because lower-bandwidth flows consume fewer network resources, leaving more available capacity for the remaining flows and thus increasing the overall number of successfully repaired flows. Generating candidate paths already ordered by their symmetric distance from the current path approximates the minimisation of routing disruption, allowing the \cd{repair/4} process to select the least disruptive valid path. Finally, it breaks ties among candidates with equal symmetric distance by delay. To limit the execution time of the heuristic strategy, we cap the number of candidate paths at $K$. Identifying them requires a shortest-path search algorithm that approximates minimum symmetric-difference distance. To minimise the symmetric-difference distance through a graph search algorithm, the exact weights to use are given by the following straightforward remark.

\begin{remark}
	\label{lem:exact-weighting}
	Let $P_{f}$ be the flow's current path, with $L_{\mathrm{old}} = L(P_{f})$ its set of links, and let $P_{f}'$ be any candidate path for it, with $L' = L(P_{f}')$. Define the edge-weight function
	\[
		w_{-1/+1}(e)=
		\begin{cases}
			-1 & \text{if } e\in L_{\mathrm{old}}, \\
			+1 & \text{otherwise}.
		\end{cases}
	\]
	Then minimising the total path weight $W(P_{f}')=\sum_{e\in L'}w_{-1/+1}(e)$ over candidate paths is equivalent to minimising $d_\triangle(P_{f},P_{f}')$ as defined in~\cref{eq:symmetric-distance}.
\end{remark}

State-of-the-art path-search algorithms we rely on, however, require non-negative edge weights \cite{astaneh2015multifailure,yen}.  We therefore show that, in our problem, the $0/2$ weighting below can be used instead, under the hypothesis that candidate paths between a given source-destination pair have similar lengths. This is a reasonable approximation for the alternative paths targeted by our repair strategy, which typically involve relatively short divergences~\cite{Augustin2007}.

\begin{lemma}[Non-negative surrogate for the $-1/+1$ weighting]
	\label{lem:positive-approx}
	Let $P_{f}$ be a flow's current path, with $L_{\mathrm{old}}=L(P_{f})$, and let $P_{f}'$ be a candidate path with $L'=L(P_{f}')$. Let
	\[
		w_{0/2}(e)=
		\begin{cases}
			0 & \text{if } e\in L_{\mathrm{old}}, \\
			2 & \text{otherwise}.
		\end{cases}
	\]
	Then the total path weight $\tilde{W}(P_{f}')=\sum_{e\in L'}w_{0/2}(e)$ satisfies
	\[
		\tilde{W}(P_{f}')
		=
		d_\triangle(P_{f},P_{f}')
		+
		|L'|-|L_{\mathrm{old}}|.
	\]
	Hence, $\tilde{W}$ is a non-negative surrogate for the exact $-1/+1$ weighting of~\Cref{lem:exact-weighting} when considering similar-length paths.
\end{lemma}

{\footnotesize
	\begin{proof}
		Let $a=|L'\cap L_{\mathrm{old}}|$ and $b=|L'\setminus L_{\mathrm{old}}|$. Then
		\[
			\tilde{W}(P_{f}')=2\,|L'\setminus L_{\mathrm{old}}|+0\,|L'\cap L_{\mathrm{old}}|=2b.
		\]
		Moreover,
		\[
			\begin{aligned}
				d_\triangle(P_{f}',P_{f})
				 & = |L'\setminus L_{\mathrm{old}}|+|L_{\mathrm{old}}\setminus L'| \\
				 & = b+\bigl(|L_{\mathrm{old}}|-a\bigr)                            \\
				 & = b-a+|L_{\mathrm{old}}|.
			\end{aligned}
		\]
		Since $a=|L'|-b$, we may rewrite
		\[
			\begin{aligned}
				d_\triangle(P_{f}',P_{f})
				 & = b-\bigl(|L'|-b\bigr)+|L_{\mathrm{old}}|    \\
				 & = 2b+|L_{\mathrm{old}}|-|L'|                 \\
				 & = \tilde{W}(P_{f}')+|L_{\mathrm{old}}|-|L'|.
			\end{aligned}
		\]
		When $|L'|=|L_{\mathrm{old}}|$, the last two terms cancel and $d_\triangle(P_{f}',P_{f})=\tilde{W}(P_{f}')$.
	\end{proof}}

\medskip\noindent
The $0/2$ weighting therefore approximates the symmetric-difference distance with an error of exactly $\bigl||L_{\mathrm{old}}|-|L'|\bigr|$ links, which is small when old and new paths have similar lengths. This assumption is consistent with empirical studies of Internet routing dynamics, which report that path changes are often localised to a few hops~\cite{paxson1997end,fazzion2025remaproute}.


\section{Experimental Assessment}
\label{experimental-results}

\noindent
This section illustrates the evaluation of \coreroute across different network topologies and two scenarios.
The first assesses how closely the heuristic strategy approximates the repair found by the cut-off exhaustive strategy (\Cref{sec:exp1}).
The second evaluates how heuristic continuous repair scales to large-scale networks, compared to from-scratch rerouting (\Cref{sec:exp2}).

\subsection{Heuristic vs (cut-off) exhaustive solution}
\label{sec:exp1}

\noindent
This experiment evaluates how closely the heuristic strategy, with $K=10$, approximates the repair found by the cut-off exhaustive strategy, which considers only paths of up to twice the graph's diameter in hops. We compare the two strategies according to the optimality criteria in \Cref{sec:valid_and_optimal_repair}, and their execution time.

\pptext{Setup}
We generate connected networks with $n\in\{20, 25, 30, 35, 40\}$ nodes in three network topologies: Erdos-Renyi (\ls{ER}), with edge probability $p=\log_2(n)/n$, Barabasi-Albert (\ls{BA}), with $m=\lfloor\log_2 n\rfloor$ and Internet-as-a-Graph (\ls{IAAG}). Hosts account for 30\% of nodes in \ls{ER}/\ls{BA} and for around 80\% in \ls{IAAG}. 
Each host provides a unique service in the network. The remaining nodes are switches with queueing delays in the range of [1, 5] ms. Links between two switches have bandwidths in $[15,35]$ Mbps for \ls{ER}/\ls{BA} and, depending on link type, in $[20,200]$ Mbps for \ls{IAAG}. Their physical lengths are in $[200,1000]$ km. 
Links connecting a host to a switch have a fixed bandwidth of $100$ Mbps and lengths in $[1,10]$ km. End-to-end delay follows from a propagation speed of $2\times10^5$ km/s and a packet size of $1500$ bytes.
The network traffic is simulated by $[3,6]$ flows. Each flow has a bandwidth requirement of $[2,8]$ Mbps, a delay tolerance of $[50,150]$ ms and connects a randomly chosen pair of services. Each problem instance starts from a valid routing configuration and has a perturbation severity in $\{25, 35, 45\}\%$, i.e., the percentage of links degraded at each epoch. The parameter ranges were chosen on the basis of preliminary experiments. 

Each instance is defined by the number of nodes, network topologies, number of flows, and perturbation severity. As an example, $(25,\mathrm{IAAG},4,35\%)$ denotes an \ls{IAAG} network with 25 nodes, 4 flows, and 35\% degraded links at each epoch. The experiment is a sequence of 10 epochs. At each epoch, selected links have their bandwidth reduced by multiplying it by a random degradation factor in $(0.05,0.3)$, which may invalidate some flows. Each repair is subject to a timeout of 1800 seconds. If it times out, the current routing is kept but epoch is excluded from the analysis.  In all cases, the resulting routing configuration is carried forward to the next epoch. Link bandwidths are restored after each epoch to avoid cumulative degradation that could disconnect the network. Each instance is evaluated over 5 seeds.\footnote{Experiment was run with SWI-Prolog 9.2.9, Python 3.12.11 and NetworkX 3.6.1 on Ubuntu 22.04.5 LTS (GNU/Linux 5.15.0-143, x86\_64), with 62~GB of RAM and an Intel Xeon Gold 5218 CPU.}

\begin{figure*}[t]
	\centering
	\includegraphics[width=.7\textwidth]{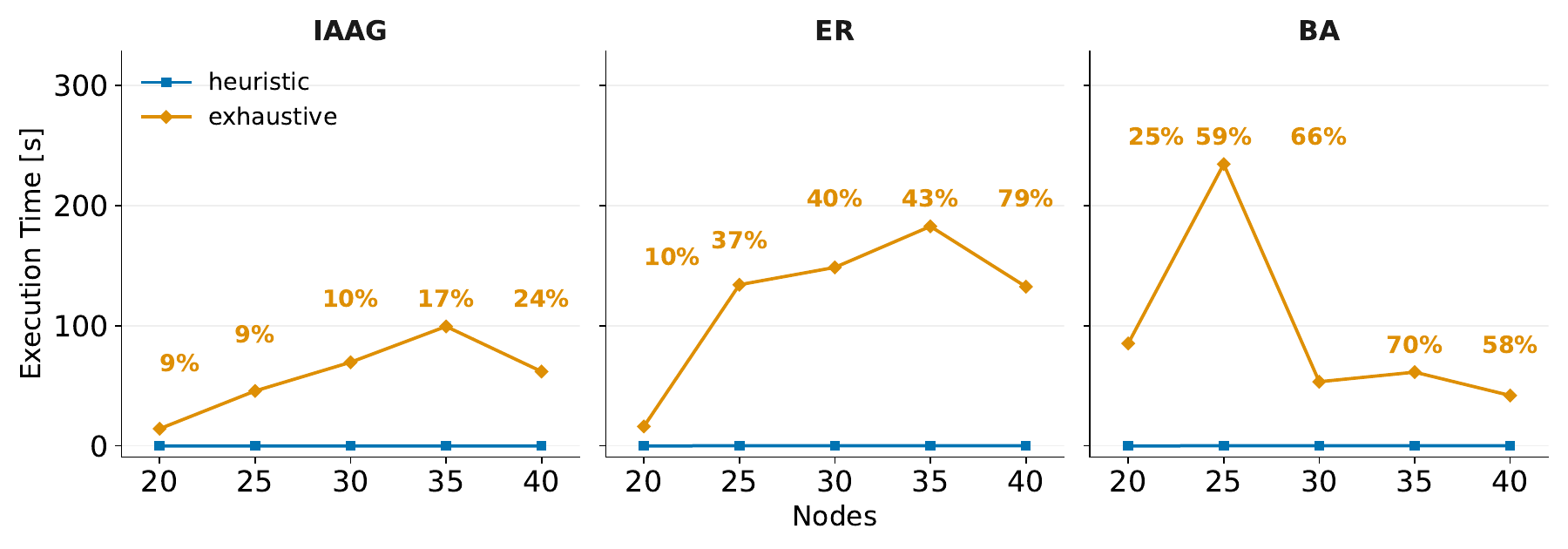}
	\caption{Execution time by nodes and topology at 6 flows with \% timed out at 1800~s per repair.}
	\label{fig:exp1-time}
\end{figure*}

\pptext{Results}
\Cref{fig:exp1-time} reports the execution time of problem instances with six flows. The mean execution time of the heuristic strategy always stays close to 0 s. The mean execution time of the exhaustive strategy over completed repairs stays under 100 s on \ls{IAAG}, under 200 s on \ls{ER} and under 300 s on \ls{BA}. The share of repairs that time out peaks at the largest network size on \ls{IAAG} and \ls{ER}, reaching 24\% and 79\% respectively, while on \ls{BA} it peaks at $35$ nodes with 70\%. 

\Cref{tab:heuristic-gap} reports the gap between the heuristic and the exhaustive strategy, pairing the two strategies epoch by epoch and considering only the epochs in which the number of KO flows is greater than zero. The failed flows gap (FF), i.e., the flows still KO after repair, never exceeds 0.3\%. The symmetric-difference distance gap (DF) is at most $+2.7\%$, and the delay gap (DE) is at most $+8.6\%$.

In the first epoch of each sequence, considering only completed repairs with at least one flow requiring attention, the heuristic strategy matches the exhaustive strategy on all criteria of \Cref{sec:valid_and_optimal_repair}  in 95.26\% of cases, with 98\% on IAAG, 95\% on BA, and 94\% on ER.
\color{black}


\begin{table*}[!t]
	\centering
\caption{Percentage gap from the exhaustive repair, by flow count and network size.}
	\label{tab:heuristic-gap}
	\begin{threeparttable}
		\begin{tabular}{c ccc ccc ccc ccc ccc}
			\toprule
			 & \multicolumn{3}{c}{$n=20$}
			 & \multicolumn{3}{c}{$n=25$}
			 & \multicolumn{3}{c}{$n=30$}
			 & \multicolumn{3}{c}{$n=35$}
			 & \multicolumn{3}{c}{$n=40$}                   \\
			\cmidrule(lr){2-4}
			\cmidrule(lr){5-7}
			\cmidrule(lr){8-10}
			\cmidrule(lr){11-13}
			\cmidrule(lr){14-16}
			Flows
			 & FF                         & DF     & DE
			 & FF                         & DF     & DE
			 & FF                         & DF     & DE
			 & FF                         & DF     & DE
			 & FF                         & DF     & DE     \\
			\midrule
			3
			 & +0.1\%                     & +1.0\% & +0.1\%
			 & +0.1\%                     & +1.8\% & +1.8\%
			 & +0.1\%                     & -0.1\% & +2.2\%
			 & +0.1\%                     & +0.6\% & +4.8\%
			 & 0.0\%                      & +0.3\% & +0.2\% \\

			4
			 & +0.1\%                     & +0.4\% & -0.4\%
			 & +0.2\%                     & -1.4\% & +1.3\%
			 & +0.2\%                     & +0.2\% & +4.1\%
			 & +0.1\%                     & +2.7\% & +7.6\%
			 & +0.1\%                     & -2.4\% & +3.2\% \\

			5
			 & +0.1\%                     & -1.3\% & +1.9\%
			 & +0.2\%                     & -2.1\% & +2.6\%
			 & +0.3\%                     & +1.3\% & +6.2\%
			 & +0.1\%                     & -1.5\% & +5.4\%
			 & +0.2\%                     & -4.9\% & +7.9\% \\

			6
			 & +0.2\%                     & -2.5\% & +3.5\%
			 & +0.3\%                     & -0.6\% & +4.1\%
			 & +0.2\%                     & +0.6\% & +4.5\%
			 & +0.1\%                     & +0.7\% & +7.0\%
			 & +0.2\%                     & -0.7\% & +8.6\% \\
			\bottomrule
		\end{tabular}

		\begin{tablenotes}[flushleft]
			\footnotesize
			\item FF = flows failed; DF = symmetric-difference distance; DE = delay.
		\end{tablenotes}

	\end{threeparttable}
	
\end{table*}

\pptext{Discussion}
The mean execution time of exhaustive strategy across completed repairs is not monotonic, because the longest repairs are the ones that time out and are excluded from the mean. Otherwise, one might expect it to increase with the number of nodes. The mean execution time of the heuristic strategy remains close to zero as the number of nodes increases. In the first epoch, the heuristic strategy matches the exhaustive repair in about 95\% of repairs across the three topologies, and on average its gap from the exhaustive repair stays under 10\% in the number of failed flows, the symmetric-difference distance, and the delay. The reported execution times of the exhaustive strategy are lower bounds on its cost, since timed-out repairs are excluded from the mean while the accuracy is measured only at the first epoch.

\subsection{Continuous repair vs from-scratch rerouting}
\label{sec:exp2}

\noindent
This experiment evaluates how heuristic continuous repair (CR) compares with heuristic from-scratch rerouting (FR) as network size and the number of flows increase. We first describe the setup, which only lists the parameters that differ from \Cref{sec:exp1}, then present and discuss the results.

\pptext{Setup}
CR is the repair strategy described in \Cref{sec:Continuous routing repair}. FR skips the partition step and reroutes every flow. Since it discards the previous routing configuration, FR otherwise minimises hop distance and delay for every flow. The network setup follows \Cref{sec:exp1}, except for the parameters listed below. Networks have $n\in\{250, 500, 750, 1000\}$ nodes and a number of flows equal to the node count times a \emph{flow factor} in $\{25, 50, 75, 100\}\%$. Bandwidths of links between two switches are in $[50,150]$ Mbps for \ls{ER}/\ls{BA} and, depending on link type, in $[100,1000]$ Mbps for \ls{IAAG}. Flow requirements, hosts, and switches use the same ranges as in \Cref{sec:exp1}. No timeout is imposed on the repair. Each instance is evaluated over 10 seeds and 20 epochs, with a perturbation severity in $\{10, 20, 30, 50\}\%$ and a degradation factor in $[0.5,1.5]$, capping the resulting bandwidth at the nominal capacity. Unlike \Cref{sec:exp1}, bandwidth changes persist across epochs, allowing both degradation and partial recovery.\footnote{Experiments were run with SWI-Prolog 10.0.2, Python 3.12.3 and NetworkX 3.6.1 on Ubuntu 24.04.4 LTS (GNU/Linux 6.8.0-124-generic, x86\_64), with 12~GB of RAM and an AMD Ryzen 7 5700U CPU.}

\pptext{Results}
\Cref{fig:speedup-all} reports the speedup, i.e., the ratio between the execution time of FR and CR. For \ls{IAAG}, the minimum speedup is $2.3\times$ and the maximum is $28.8\times$. For \ls{ER}, the minimum is $4.2\times$ and the maximum is $37.6\times$. For \ls{BA}, the minimum is $6.1\times$ and the maximum is $54.4\times$.

\Cref{fig:exp2-disruption-delay} reports the symmetric-difference distance as a function of the mean end-to-end delay at $n=1000$, flow factor $1.0$, i.e. 1000 flows and perturbation severity $50\%$. CR keeps the symmetric-difference distance below 200 on \ls{BA} and below 300 on \ls{ER} and \ls{IAAG}, whereas FR reaches about 400 on \ls{BA} and between 500 and 600 on \ls{ER} and \ls{IAAG}. The mean end-to-end delay of CR and FR stays below 25 ms in all topologies and epochs with CR slightly above FR at epoch 19. As per \Cref{tab:flows-changed-mean}, the mean percentage of flows whose path changes after repair is lower for CR than for FR at every perturbation severity, up to $1.67\%$ for CR, against $2.99\%$ for FR. 

\vspace{-2mm}
\begin{table}[H]
	\centering
	\caption{Average percentage of flows changed for CR and FR, by topology and perturbation}
	\label{tab:flows-changed-mean}
	\begin{tabular}{lcccccc}
		\toprule
		& \multicolumn{2}{c}{\textbf{IAAG}} & \multicolumn{2}{c}{\textbf{ER}} & \multicolumn{2}{c}{\textbf{BA}} \\
		\cmidrule(lr){2-3} \cmidrule(lr){4-5} \cmidrule(lr){6-7}
		\textbf{Perturbation} & CR & FR & CR & FR & CR & FR \\
		\midrule
		10\% & 0.13 & 0.27 & 0.04 & 0.24 & 0.03 & 0.31 \\
		20\% & 0.37 & 0.76 & 0.12 & 0.63 & 0.10 & 0.73 \\
		30\% & 0.70 & 1.36 & 0.34 & 1.12 & 0.23 & 1.21 \\
		50\% & 1.67 & 2.99 & 1.03 & 2.58 & 0.75 & 2.72 \\
		\bottomrule
	\end{tabular}
\end{table}

\begin{figure*}[t]
	\centering
	\includegraphics[width=0.7\textwidth]{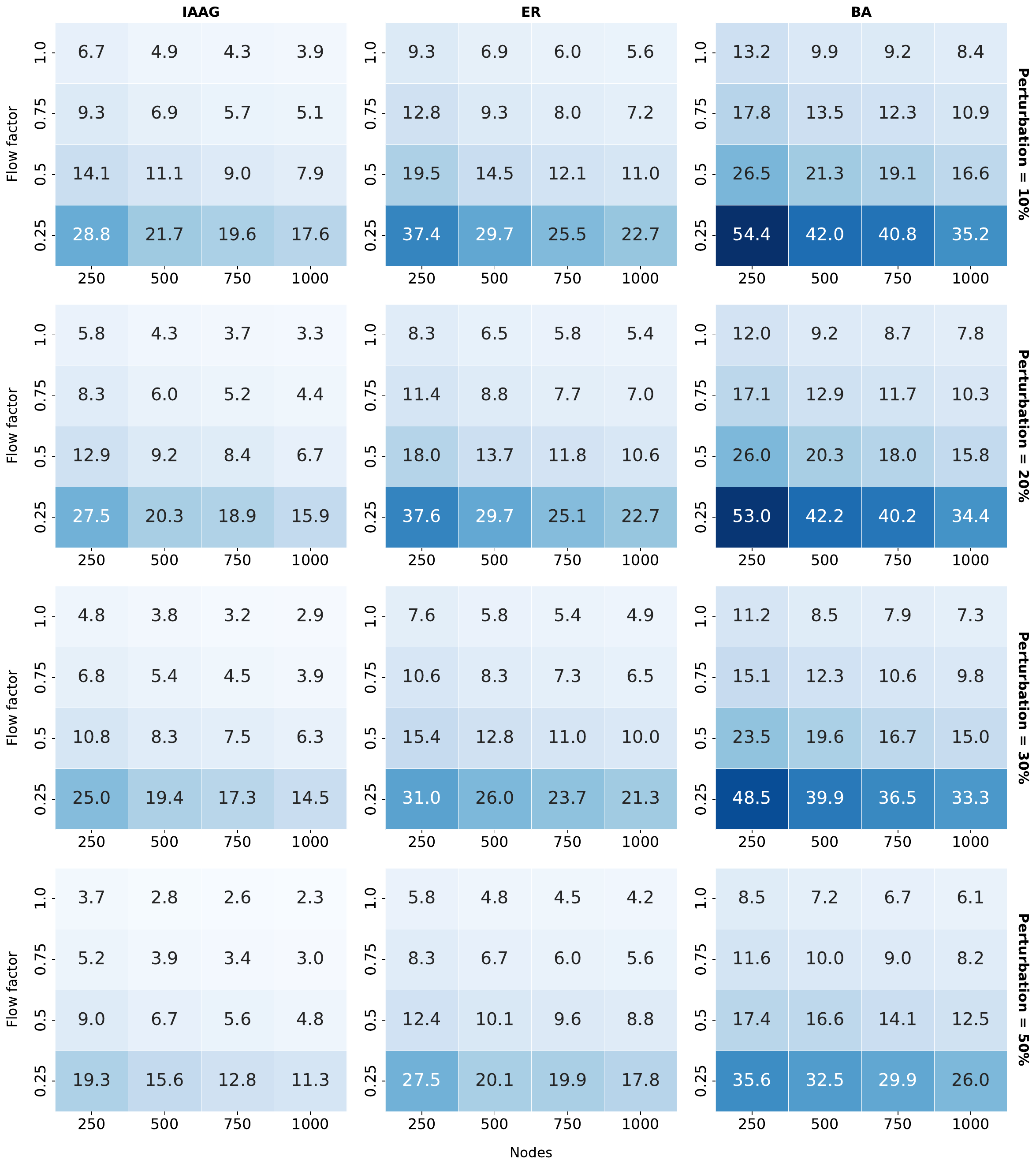}
	\caption{Speed-up $T_{FR}/T_{CR}$ by nodes and flow factor, for each perturbation severity (rows) and topology (columns).}
	\label{fig:speedup-all}
\end{figure*}

\begin{figure*}[t]
	\centering
	\includegraphics[width=0.7\textwidth]{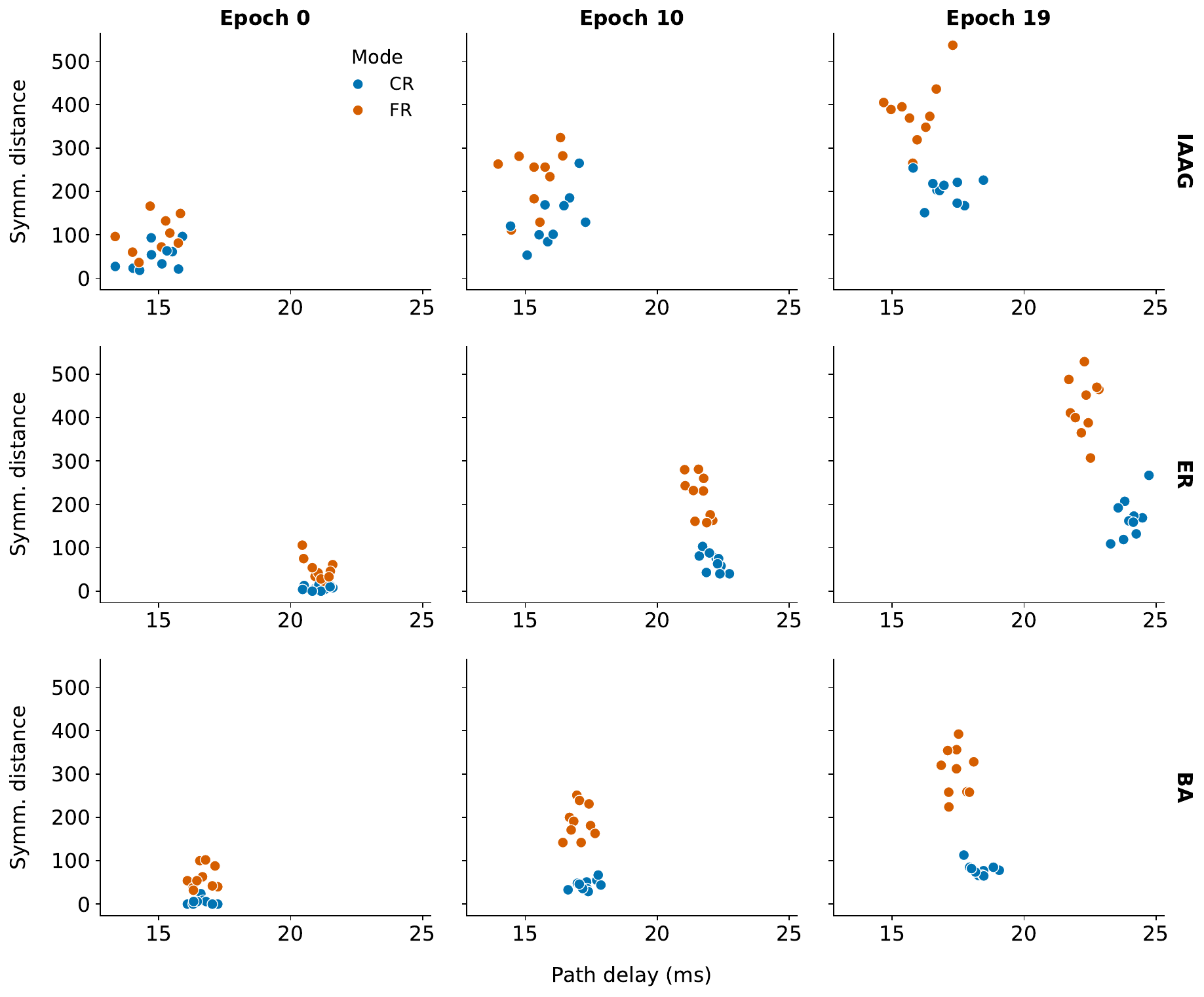}
	\caption{Symmetric-difference distance against average path delay, by topology (rows) and epoch (columns).}
	\label{fig:exp2-disruption-delay}
\end{figure*}

\vspace{-3.5mm}
\pptext{Discussion}
Across all evaluated scenarios, CR is consistently faster than FR, with speedups ranging from $2.3\times$ to $54.4\times$. Averaging the speedups across the 192 experimental configurations yields a $14.1\times$ improvement, where each speedup is computed as the ratio between the mean execution times of FR and CR for that configuration. Moreover, aggregating the results across all configurations, CR reduces the average percentage of changed flows by 63.2\% and the average symmetric-difference distance by 71.1\% compared with FR.

These results confirm that continuous repair substantially limits routing modifications over consecutive network variations. These benefits come at the cost of only a 0.8\% increase in average end-to-end delay, showing that preserving valid routing decisions improves reconfiguration efficiency while maintaining comparable end-to-end performance.
\color{black}

\vspace{-2mm}
\section{Related work}
\label{related-work}

\noindent
Several works have investigated how routing configurations can be adapted in SDN settings, while limiting the disruption caused by network variations. NetGen~\cite{saha2015netgen}, for instance, synthesises minimal modifications to an existing data-plane configuration to satisfy newly specified network policies.

More closely related to the problem considered in this work, \textcite{tajiki2017optimal} formulate QoS-aware network reconfiguration as a global optimisation problem that minimises routing changes while satisfying bandwidth constraints.
While both approaches aim at limiting routing disruption, our continous reasoning approach explicitly preserves all routes that remain valid after a network variation, restricting the search space to flows requiring repair. Furthermore, while \textcite{tajiki2017optimal} requires a feasible rerouting for all flows, we account for scenarios where only a subset of the affected flows can be repaired, prioritising the number of repaired flows over routing disruption and, subsequently, minimising end-to-end delay.

On a similar line, \textcite{paris2016dynamic} study dynamic routing optimisation in SDN under traffic arrivals, departures, and failures, balancing routing optimality against reconfiguration cost. \textcite{8672627} address an SDN-based Internet service provider (ISP) context where both bandwidth and delay must be guaranteed. They cast the problem as the minimization of network update overhead and the link utilization. \textcite{astaneh2015multifailure} address network changes reactively rerouting flows invalidated by a link failure while minimizing flow-table operations, their path-search technique is close to ours, biasing with 0/1 edge weighting. From a more theoretical perspective, \textcite{nasrabadi2013robust} study incremental shortest paths under uncertain arc costs, allowing an initial path to be modified within a bounded distance $K$. \textcite{fluschnik2023multistage} study the related \textsc{Multistage $s$-$t$ Path}, bounding the symmetric difference between selection of consecutive paths in a graph with unweighted links. Their contribution is a complexity classification. On the opposite side, there are also works aimed at finding \emph{diverse} (shortest) paths, that is, paths that are dissimilar with respect to each other according to various measures~\cite{luo2022diversified}, including the sum of symmetric differences between paths found~\cite{hanaka2022computing}.

Continuous reasoning reduces the scope of runtime decision-making by restricting it to the affected elements. It has been applied to the management of multi-service applications in cloud-IoT and cloud-edge environments~\cite{Forti26SepLogic,forti2022declarative}, where the previous placement is used to identify the services affected by changes and reassign only those services, and later to QoS-aware deployment adaptation and optimisation~\cite{herrera2024multilayered}. \textcite{massa2022daplacer} also use it with SDN routing in DAPlacer, which jointly determines service placements and data routes. In contrast with the works above, our contribution is to introduce \emph{continuous routing repair} as a standalone problem. It consists in repairing flows under bandwidth and delay requirements, with minimum changes and explicit preservation of the routings.
\vspace{-3mm}
\section{Concluding remarks}
\label{conclusions}

\noindent
This article introduced continuous reasoning for routing repair in software-defined networks. When flows no longer satisfy their QoS requirements, \coreroute preserves valid routes and attempts to repair the remaining flows while limiting changes to their previous routing paths.
To this end, after showing NP-hardness of the considered problem, we have proposed both a cut-off exhaustive strategy and a heuristic repair strategy, and implemented them in the \coreroute prototype. 

Our experimental assessment has shown that the heuristic
strategy matches the exhaustive repair in 95\% of repairs,
and that more generally its gap stays under 10\% on every
criterion. 
On small-scale networks, the heuristic strategy has an execution time that remains close to zero, whereas the
exhaustive strategy already incurs repairs that time out
after 1800 s. In our experiments on large-scale networks, continuous repair achieves a mean speedup of 14.1$\times$ over from-scratch rerouting, reaching up to 54.4$\times$, reducing the average percentage of changed flows by 63.2\% and the average symmetric-difference distance by 71.1\%, at the cost of only 0.8\% higher average end-to-end delay. Thus, continuous reasoning enables faster and less disruptive adaptation of routing configurations while maintaining comparable end-to-end performance.

As future work, we plan to \begin{itemize}
    \item[(\textit{i})] extend the considered characteristics and requirements of the network flows to be routed, e.g. financial or energy-related considerations,
    \item [(\textit{ii})] identify and adapt existing algorithms for path enumeration to be driven by symmetric-difference distance, so as to extend the search space explorable by the proposed exhaustive strategy, and
    \item [(\textit{iii})] integrate \coreroute within an actual SDN controller to assess it over cloud--edge testbed resources, and to measure changes in the forwarding state introduced by continuous reasoning.    
\end{itemize}


\vspace{-2mm}

\AtNextBibliography{\footnotesize}
\printbibliography

\end{document}